\documentclass{amsart}

\usepackage{amssymb,amsfonts, latexsym,amsmath,hhline,array,longtable}
\usepackage{pdfsync,color, comment,colortbl, mathrsfs,stmaryrd,cite,graphicx,yfonts}

\usepackage{ifpdf}
\ifpdf \usepackage[colorlinks=true, citecolor=blue, linkcolor=blue, urlcolor=blue]{hyperref} \fi

\newcommand{\cal}{\mathcal}

\newtheorem{formula}{}[section]
\newtheorem{definition}[formula]{Definition}
\newtheorem{corollary}[formula]{Corollary}
\newtheorem{remark}[formula]{Remark}
\newtheorem{lemma}[formula]{Lemma}
\newtheorem{theorem}[formula]{Theorem}
\newtheorem*{claim}{Claim}
\newtheorem{proposition}[formula]{Proposition}

\def\thrm{\begin{theorem}}
\def\thrml#1{\begin{theorem}\label{#1}}
\def\ethrm{\end{theorem}}
\def\rmrk{\begin{remark}}
\def\rmrkl#1{\begin{remark}\label{#1}}
\def\ermrk{\end{remark}}
\def\dfntn{\begin{definition}}
\def\dfntnl#1{\begin{definition}\label{#1}}
\def\edfntn{\end{definition}}
\def\nmrt{\begin{enumerate}}
\def\enmrt{\end{enumerate}}
\def\tm#1{\item[{\rm (#1)}]}
\def\qtnl#1{\begin{equation}\label{#1}}
\def\eqtn{\end{equation}}
\def\lmm{\begin{lemma}}
\def\lmml#1{\begin{lemma}\label{#1}}
\def\elmm{\end{lemma}}
\def\crllr{\begin{corollary}}
\def\crllrl#1{\begin{corollary}\label{#1}}
\def\ecrllr{\end{corollary}}
\def\css{\begin{cases}}
\def\ecss{\end{cases}}
\def\prpstn{\begin{proposition}}
\def\prpstnl#1{\begin{proposition}\label{#1}}
\def\eprpstn{\end{proposition}}
\def\prf{\begin{proof}}
\def\eprf{\end{proof}}
\def\clm{\begin{claim}}
\def\eclm{\end{claim}}

\def\cS{{\cal S}}

\def\mF{{\mathbb F}}

\def\mZ{{\mathbb Z}}

\DeclareMathOperator{\aut}{Aut}

\DeclareMathOperator{\AG}{AG}
\DeclareMathOperator{\AGL}{AGL}
\DeclareMathOperator{\AGaL}{A{\rm \Gamma}L}
\DeclareMathOperator{\cay}{Cay}
\DeclareMathOperator{\Char}{char}
\DeclareMathOperator{\CI}{CI}

\DeclareMathOperator{\dir}{dir}

\DeclareMathOperator{\GL}{GL}

\DeclareMathOperator{\iso}{Iso}

\DeclareMathOperator{\PG}{PG}

\DeclareMathOperator{\PGL}{PGL}
\DeclareMathOperator{\PGaL}{P\Gamma L}

\DeclareMathOperator{\sym}{Sym}

\def\ov{\overline}

\begin{document}

\title[Isomorphism testing of direction graphs]{On isomorphism testing of strongly regular direction graphs}

\author{Mikhail Muzychuk}
\address[Mikhail Muzychuk]{Ben-Gurion University,
Beer-Sheva, Israel}
\email{misha.muzychuk@gmail.com}

\author{Ilia Ponomarenko}
\address[Ilia Ponomarenko]{School of Mathematical Sciences, Hebei Key Laboratory of Computational Mathematics and Applications, Hebei Normal University, Shijiazhuang 050024, P. R. China,\newline
St. Petersburg Department of Steklov Mathematical Institute, Russia}
\email{inp@pdmi.ras.ru}

\author{Chi Hoi Yip}
\address[Chi Hoi Yip]{Department of Mathematics,
The Hong Kong University of Science and Technology,
Hong Kong}
\email{machyip@ust.hk}
\subjclass[2020]{05C60, 05C25, 05E30}
\keywords{direction graph, isomorphism, automorphism}
\date{}

\begin{abstract}
Let $\mF$ be a finite field of order $q$. For $D\subseteq\PG(1,\mF)$, the direction graph $X(\mF,D)$ has vertex set $\mF^2$, with two distinct vertices adjacent if and only if the line joining them in $\AG(2,\mF)$ has direction in $D$. We identify a class containing almost all direction graphs as $q\to\infty$ through prime powers. Every isomorphism from a graph in this class to any direction graph over the same field belongs to $\AGaL(2,\mF)$. This yields an isomorphism test running in time polynomial in $q$, with the field and direction sets given explicitly. We also prove that isomorphism testing takes polynomial time whenever the degree of~$\mF$ over its prime subfield is bounded. Finally, it is shown that almost all direction graphs have no automorphisms other than translations and nonzero scalar multiplications.
\end{abstract}

\maketitle

\section{Introduction}
Strongly regular graphs (SRGs) have long been viewed as a difficult class for graph isomorphism testing. Babai's quasipolynomial-time algorithm \cite{Babai2016GI} applies to this class, while the existence of a polynomial-time algorithm remains open. This motivates the study of large families of SRGs for which isomorphism can be tested in polynomial time.

Some families of SRGs contain very few pairwise nonisomorphic graphs of each order. Other families contain many nonisomorphic graphs with the same parameters. For instance, the constructions by Fon-Der-Flaass~\cite{FonDerFlaass2002} yield a prolific family of such graphs, and polynomial-time isomorphism testing has been established for a large subfamily~\cite{CaiGGP2025}. In this note, we consider direction graphs, a class of SRGs with Latin square parameters, and prove that isomorphism testing for almost all such graphs takes polynomial time.

\dfntn
Let $\mF$ be a finite field of order $q$, and let $D\subseteq\PG(1,\mF)$. The \emph{direction graph} $X=X(\mF,D)$ has vertex set $\mF^2$, with distinct vertices adjacent if and only if the line joining them  in $\AG(2,\mF)$  has direction (or slope) in $D$. 
\edfntn

Put $m=|D|$. For $m=0$, the graph $X$ is empty; for $m=1$, it is the disjoint union of $q$ complete graphs of order $q$; for $m=2$, it is isomorphic to the Hamming graph $H(2,q)$; and for $m=q+1$, it is complete. For $2\le m\le q$, the graph is strongly regular with Latin square parameters~\cite{BrouwerM2022}. Direction graphs are precisely the collinearity graphs of Desarguesian nets obtained by selecting parallel classes in $\AG(2,\mF)$~\cite{BrouwerGSY2026}. For odd $q$ and $1\le m\le q$, they coincide, up to isomorphism, with the Peisert-type graphs of type $(m,q)$~\cite{Yip2024}.
  
We consider the following isomorphism problem, in which an explicit representation of the field $\mF$ is supplied as part of the input, together with the two direction sets.\medskip
 
 {\bf Problem A.} Given an explicit representation of a finite field $\mF$ and direction sets $D,D'\subseteq\PG(1,\mF)$, determine whether the graphs $X(\mF,D)$ and $X(\mF,D')$ are isomorphic.\medskip
 
For $\mF=\mF_p$ with $p\ge5$ prime and $2|D|=p+1$, the special case of Problem~A with $D'=\PG(1,\mF)\setminus D$ was studied in~\cite{KKW16}.
 
Let $p=\Char(\mF)$. Problem A can be solved in time polynomial in $n=q^2$ whenever $q=p$ or $p^2$. Indeed, put $H=(\mF^2,+)$ and let $S_D$ consist of the nonzero vectors whose directions belong to $D$. Then
 $$
 X(\mF,D)=\cay(H,S_D).
 $$
 In these two cases, $H$ is isomorphic to $C_p^r$ with $r=2$ or $4$, respectively, and is a $\CI$-group~\cite{AlspachN1999,HirasakaM2001}. Hence the two graphs are isomorphic if and only if some automorphism of $H$ maps $S_D$ onto $S_{D'}$. Choosing an $\mF_p$-basis identifies $\aut(H)$ with $\GL(r,p)$, whose order is less than $n^r$. The given representation of $\mF$ allows us to enumerate these automorphisms and test their action on the connection sets in time polynomial in~$n$.
  
 The above argument does not extend directly to arbitrary prime powers. Elementary abelian groups of sufficiently large rank need not be $\CI$-groups~\cite{Somlai2011}. Moreover, $|\aut(H)|$ is not bounded by a polynomial in $q^2$ with a uniform exponent when the degree of $\mF$ over its prime subfield is unbounded. We use the following version of the CI-property for graphs invariant under a prescribed permutation group.
  
\dfntnl{100726c}
Let $G\le\sym(\Omega)$. A $G$-invariant graph $X$ on $\Omega$ is called a $\CI$-graph with respect to $G$ if every $G$-invariant graph on $\Omega$ isomorphic to $X$ is the image of $X$ under an element of the normalizer $N_{\sym(\Omega)}(G)$.
\edfntn

A special case of the above concept appeared in~\cite{HirokiK2014} for a cyclic semiregular group $G$ with two orbits. The CI-property is automatic when $G$ is trivial or $2$-transitive. When $G$ is regular, it coincides with the usual CI-property for Cayley graphs over $G$ in the sense of Babai~\cite{Babai1977}. 

Babai's criterion extends to this setting: a $G$-invariant graph $X$ is a CI-graph with respect to $G$ if and only if every subgroup of $\aut(X)$ permutation equivalent to $G$ is conjugate to $G$ in $\aut(X)$. Indeed, $X$ is a CI-graph  if and only if for all $a\in\sym(\Omega)$ with $G\leq \aut(X^{a^{-1}})$ there exists $g\in N_{\sym(\Omega)}(G)$ such that $X^{a^{-1}}=X^g$, or, equivalently, $ga\in\aut(X)$, which means exactly that $G^{ga} = G^a$, i.e., $G^a$ is conjugate to~$G$ in $\aut(X)$.

Translations and nonzero scalar multiplications preserve every direction. Hence every direction graph $X(\mF,D)$ is invariant under
$$
G=T\rtimes Z\le\AGL(2,\mF),
$$
where $T$ is the translation group of $\mF^2$ and $Z$ is the subgroup of scalar matrices of~$\GL(2,\mF)$. 

We do not know whether every direction graph is a $\CI$-graph with respect to~$G$. The following theorem shows that almost all direction graphs have this property. In all probabilistic statements, each direction is included in $D$ independently with probability $1/2$. The expression ``almost all'' means that the probability tends to $1$ as $q\to\infty$ through prime powers.

\thrml{290626c}
As $q\to\infty$ through prime powers, almost all direction graphs over~$\mF_q$ are $\CI$-graphs with respect to $G$.
\ethrm

The $G$-invariant graphs on $\Omega=\mF^2$ are precisely the direction graphs over~$\mF$: their connection sets are unions of the $Z$-orbits on $\mF^2\setminus\{0\}$. The normalizer of~$G$ in $\sym(\Omega)$ is $\AGaL(2,\mF)$, whose elements can be enumerated in time polynomial in $n=q^2$. If $X(\mF,D)$ is a $\CI$-graph with respect to~$G$, then it is isomorphic to $X(\mF,D')$ if and only if some element of this normalizer maps one graph onto the other. Testing these maps yields the following consequence of Theorem~\ref{290626c}.

\thrml{110726c}
There is an algorithm running in time polynomial in $q^2$ with the following property. As $q\to\infty$ through prime powers, for almost all $D\subseteq\PG(1,\mF_q)$, the algorithm correctly solves Problem A for every $D'\subseteq\PG(1,\mF_q)$.
\ethrm

To prove these results, we introduce the following notion of genericity. We will show that almost every direction graph is generic or has a generic complement (Theorem~\ref{080726a}). By a subline defined over a proper subfield $\mF'$ of $\mF$, we mean a set $g(\PG(1,\mF'))$, where $g\in\PGL(2,\mF)$.

\dfntnl{110726e}
A direction graph $X=X(\mF,D)$ is said to be generic if it satisfies the following two conditions:
\nmrt
\tm{G1} each $q$-clique of $X$ is an affine line in $\AG(2,\mF)$, 
\tm{G2} $D$ is not contained in any subline of $\PG(1,\mF)$ defined over a proper subfield.
\enmrt
\edfntn

For examples and further discussion of direction graphs satisfying~(G1), including Paley graphs of square order and certain generalizations, see~\cite{XiongYip2026,Yip2026} and the references therein.

We do not have a polynomial-time test for genericity in general. Condition (G2) can be checked in polynomial time, while condition (G1) holds automatically when $|D|<\sqrt q+1$, by Theorem~\ref{090726t}. Thus genericity can be tested in polynomial time in this range. The isomorphism algorithm does not require a test for genericity.

\thrml{110726cu}
Let $X=X(\mF,D)$ be a generic direction graph over a finite field $\mF$ of order at least~$3$, and assume that $|D|\ge 3$. Then for every direction graph $X'=X(\mF,D')$, 
\qtnl{140726f}
\iso(X,X')\subseteq \AGaL(2,\mF).
\eqtn
In particular, $\aut(X)\le \AGaL(2,\mF)$.
\ethrm

Theorem~\ref{110726cu}, together with the description of the normalizer of $G$, shows that every generic direction graph with at least three directions is a $\CI$-graph with respect to $G$. Almost all direction sets satisfy $3\le|D|\le q-2$. Hence Theorem~\ref{080726a} yields Theorem~\ref{290626c}, since the CI-property is preserved under complementation. The automorphism-group bound also holds for almost all direction graphs, since $\aut(X)=\aut(\ov X)$.

We also prove that every isomorphism between direction graphs with $3\le |D|\le q-2$ is affine over the prime subfield (Theorem~\ref{041126a}). This gives a polynomial-time solution to Problem A whenever the degree of $\mF$ over its prime subfield is bounded. We further determine the full automorphism group of almost all direction graphs.

\thrml{041126d}
As $q\to\infty$ through prime powers, almost all direction graphs $X=X(\mF,D)$ satisfy
$$
\aut(X)=T\rtimes Z.
$$
\ethrm

Since translations and nonzero scalar multiplications preserve every direction graph, this group is the smallest possible. The theorem also yields asymptotic formulas for the number of isomorphism classes, both for all direction graphs and for those with $\lfloor(q+1)/2\rfloor$ directions (Corollary~\ref{051126e}).

Theorems~\ref{080726a} and~\ref{110726cu} are proved in Sections~\ref{070726a} and~\ref{120726t}, respectively. The first proof uses a generalization of R\'{e}dei's theorem on directions determined by the graph of a function over a finite field~\cite{BlokhuisBBSS1999,Ball2003}; the second uses an elementary rigidity argument for nets. Section~\ref{120726f} contains the proofs of the further results stated above and their enumerative consequences. Section~\ref{open-problems} discusses open problems and extensions to affine planes and spreads.

\section{Generic direction graphs}\label{070726a}

\subsection{Preliminaries}
Let $\mF$ be a finite field of order $q$. We identify the directions of lines in $\AG(2,\mF)$ with the points of $\PG(1,\mF)$. For distinct points $\alpha=(x,y)$ and $\alpha'=(x',y')$, the direction determined by them is
$$
\dir(\alpha,\alpha')=(x-x':y-y')\in\PG(1,\mF).
$$
For a subset $U\subseteq\mF^2$, let $\dir(U)$ be the set of directions determined by pairs of distinct points of~$U$.

We use the following generalization of R\'{e}dei's theorem, due to Blokhuis, Ball, Brouwer,
Storme, and Sz\H{o}nyi~\cite{BlokhuisBBSS1999,Ball2003}, on the number of directions determined by the graph of a function over a finite field.

\begin{theorem}[Ball~{\cite[Theorem~1.1]{Ball2003}}]
\label{090726t}
Let $U$ be the graph of a function $f:\mF\to\mF$ in $\AG(2,q)$, and suppose that $U$ is not an affine line. Put $N=|\dir(U)|$. Then either $N\ge(q+3)/2$, or there exists a proper subfield $\mF_s<\mF$ such that
$$
\frac qs+1\le N\le \frac{q-1}{s-1}.
$$
Moreover, if $s>2$ in the second case, then $U=a+L$, where $a\in\mF^2$ and $L$ is an $\mF_s$-linear subspace of size~$q$. In particular, $\dir(U)=\dir(L)$.
\end{theorem}

We now apply Theorem~\ref{090726t} to the $q$-cliques of direction graphs. The following lemma describes their structure when $2|D|\le q+1$.

\lmml{090726a}
Assume that $2|D|\le q+1$, and put $p=\Char(\mF)$. Then every $q$-clique~$S$ of $X(\mF,D)$ is an affine $\mF_p$-subspace. If $S$ is not an affine line, then it is an affine $\mF_s$-subspace for some proper subfield $\mF_s<\mF$ with $s>2$, and $|\dir(S)|\ge\sqrt q+1$.
\elmm
\prf
Let $S$ be a $q$-clique of $X(\mF,D)$. If $S$ is an affine line, then it is an affine $\mF_p$-subspace. Suppose that $S$ is not an affine line. Since $\dir(S)\subseteq D$ and $2|D|\le q+1$, some direction is missing. After a linear change of coordinates, we may assume that this direction is vertical. Since $|S|=q$, every vertical line then contains exactly one point of $S$, so
$$
S=\{(x,f(x)):x\in\mF\}
$$
for some function $f:\mF\to\mF$.

Put $N=|\dir(S)|$. Since $2N\le2|D|\le q+1$, Theorem~\ref{090726t} gives a proper subfield $\mF_s<\mF$ such that $N\ge q/s+1$. If $s=2$, then $2N\ge q+2$, a contradiction. Thus $s>2$, and the structural conclusion of the theorem shows that $S$ is an affine $\mF_s$-subspace. Undoing the linear change of coordinates preserves this property. Since $s\le\sqrt q$, we have
$$
|\dir(S)|=N\ge q/s+1\ge\sqrt q+1.
$$
Finally, $\mF_p\le\mF_s$, so $S$ is also an affine $\mF_p$-subspace.
\eprf

\subsection{Asymptotics}
For $D\subseteq\PG(1,\mF)$, put $\ov D=\PG(1,\mF)\setminus D$. The graphs $X(\mF,D)$ and $X(\mF,\ov D)$ are complementary. The following theorem is implicit in the proof of~\cite[Proposition 3.1]{Yip2024}; we include a short proof for completeness.

\thrml{080726a}
As $q\to\infty$ through prime powers, for almost all $D\subseteq\PG(1,\mF_q)$, at least one of the graphs $X(\mF_q,D)$ and $X(\mF_q,\ov D)$ is generic.
\ethrm
\prf
Put $\mF=\mF_q$ and $p=\Char(\mF)$. Choose $D_0\in\{D,\ov D\}$ such that $2|D_0|\le q+1$. We show that $X(\mF,D_0)$ is generic with probability tending to~$1$.

Suppose that (G1) fails for $X(\mF,D_0)$, and let $S$ be a $q$-clique that is not an affine line. By Lemma~\ref{090726a}, a translate $L$ of $S$ is an $\mF_p$-linear subspace of size $q$ such that
$$
|\dir(L)|\ge\sqrt q+1,\qquad \dir(L)\subseteq D_0.
$$
Put $d=\log_p q$. There are at most $q^{2d}$ $\mF_p$-linear subspaces of $\mF^2$ of size $q$, since each admits a basis consisting of $d$ vectors of $\mF^2$. Fix such a subspace $L$ with $r=|\dir(L)|\ge\sqrt q+1$. The events $\dir(L)\subseteq D$ and $\dir(L)\subseteq\ov D$ are disjoint and each has probability $2^{-r}$. Hence
$$
\Pr(\dir(L)\subseteq D_0)\le2^{1-r}\le2^{-\sqrt q}.
$$
By the union bound,
\qtnl{280926h}
\Pr(\text{(G1) fails for }X(\mF,D_0))
\le q^{2d}\,2^{-\sqrt q}\to0,
\eqtn
since $d\le\log_2 q$.

A subline defined over a proper subfield $\mF_s<\mF$ has $s+1\le\sqrt q+1$ points. Thus $|D_0|>\sqrt q+1$ implies (G2). Put $k=\lfloor\sqrt q+1\rfloor$. If $|D_0|\le k$, then either $|D|\le k$ or $|\ov D|\le k$. Hence
\qtnl{280926g}
\begin{aligned}
	\Pr(|D_0|\le k)
	&\le 2^{-q}\sum_{i=0}^k\binom{q+1}{i}\\
	&\le 2^{-q}(k+1)(q+1)^k\to0.
\end{aligned}
\eqtn
Together with~\eqref{280926h}, this shows that $X(\mF,D_0)$ is generic with probability tending to~$1$.
\eprf

\section{Proof of Theorem~\ref{110726cu}}\label{120726t}
Throughout this section, we fix a prime power $q>2$ and write $\mF=\mF_q$.

The following observation will be used in the proofs of Lemma~\ref{100726a} and Theorem~\ref{041126a} to establish affineness over the prime field. It is closely related to the normality criterion in~\cite[Lemma~5]{HanakiHP2022}.

\clm
Let $V,V'$ be finite vector spaces over $\mF_p$, where $p$ is prime, and let $U_1,U_2,U_3\le V$ and $U'_1,U'_2,U'_3\le V'$ satisfy
$$
V=U^{}_i\oplus U^{}_j,\qquad V'=U'_i\oplus U'_j
\qquad(1\le i<j\le3).
$$
If a bijection $f:V\to V'$ maps cosets of $U_i$ onto cosets of $U'_i$ for $i=1,2,3$, then $f$ is affine over $\mF_p$.
\eclm
\prf
After a translation in $V'$ and linear changes of coordinates, we may assume that $V=V'=W\oplus W$ for some $\mF_p$-vector space $W$, that $f(0)=0$, and that both triples are
$$
W\times\{0\},\qquad \{0\}\times W,\qquad
\{(a,a):a\in W\}.
$$

Preservation of the first two classes of cosets gives $f(a,b)=(u(a),v(b))$, where $u,v:W\to W$ are bijections fixing $0$. The diagonal is preserved, so $u=v$. For $a,b\in W$, the point $(a,a+b)$ belongs to the diagonal coset through $(0,b)$. Its image therefore belongs to the diagonal coset through $(0,u(b))$, which gives
$$
u(a+b)=u(a)+u(b).
$$
Thus $u$ is additive and hence $\mF_p$-linear, so $f$ is linear in these coordinates. Undoing the normalization shows that $f$ is affine over $\mF_p$.
\eprf

We now apply the claim to Desarguesian nets, whose parallel classes consist of cosets of one-dimensional $\mF$-subspaces. For $D\subseteq\PG(1,\mF)$, let $N(\mF,D)$ denote the $|D|$-net with point set $\mF^2$ whose lines are the affine lines with directions in $D$. An isomorphism between two nets is a bijection between their point sets that maps the lines of one net bijectively onto those of the other.

The following rigidity result is a special case of~\cite[Corollary~3.7, $n=1$]{CaraRV2014}. We give a direct proof, using the preceding claim and a subfield argument related to~\cite[Lemma~4 and Theorem~2]{HanakiHP2022}. In that work the relevant directions are fixed individually, whereas here they may be mapped to different directions.

\lmml{100726a}
Let $D,D'\subseteq\PG(1,\mF)$, and assume that $|D|\ge3$ and $D$ satisfies condition~{\rm (G2)}. Then every isomorphism from $N(\mF,D)$ to $N(\mF,D')$ is induced by an element of $\AGaL(2,\mF)$ whose action on directions maps $D$ onto $D'$.
\elmm
\prf
Let $f$ be an isomorphism from $N(\mF,D)$ to $N(\mF,D')$. Two distinct lines of either net are parallel if and only if they are disjoint, so $f$ maps parallel classes onto parallel classes. The subspaces corresponding to any two distinct directions are complementary over the prime subfield. Applying the claim to three parallel classes, we conclude that $f$ is affine over the prime subfield.

After affine changes of coordinates over $\mF$ in the two planes, we may assume that $f(0)=0$ and that $f$ preserves the horizontal, vertical, and diagonal directions. These changes preserve condition~(G2). Since $f$ is additive, it then has the form
$$
f(x,y)=(u(x),u(y)),
$$
where $u:\mF\to\mF$ is an additive bijection. Composing with a scalar multiplication in the target plane, we may further assume that $u(1)=1$.

For every finite direction $t\in D$, the line $\{(x,tx):x\in\mF\}$ is mapped to the line through $0$ and $(1,u(t))$. Hence $u(tx)=u(t)u(x)$ for all $x\in\mF$. Put
$$
K=\{t\in\mF:\ u(tx)=u(t)u(x)\text{ for all }x\in\mF\}.
$$
We have $0,1\in K$, and additivity of $u$ shows that $K$ is closed under addition and additive inverses. For $s,t\in K$ and $x\in\mF$, we have
$$
u(stx)=u(s)u(tx)=u(s)u(t)u(x)=u(st)u(x).
$$
Thus $K$ is a finite subring of $\mF$ containing $1$, and hence is a subfield. Every finite direction in $D$ belongs to $K$, so $D\subseteq\PG(1,K)$. Condition~(G2) now gives $K=\mF$, and therefore $u$ is a field automorphism. Undoing the changes of coordinates, we conclude that
$f\in\AGaL(2,\mF)$ and that its action on directions maps $D$ onto $D'$.
\eprf

We are now ready to prove Theorem~\ref{110726cu}. Let $X=X(\mF,D)$ be a generic direction graph and let $X'=X(\mF,D')$ be another direction graph. Let $f\in\iso(X,X')$.

Every line of $N(\mF,D')$ is a $q$-clique of $X'$, so its inverse image under $f$ is a $q$-clique of $X$. By (G1), this inverse image is an affine line, and its direction belongs to $D$. Thus $f^{-1}$ maps lines of $N(\mF,D')$ to lines of $N(\mF,D)$. Comparing the degrees of $X$ and $X'$ gives $|D|=|D'|$, so the two nets have the same number of lines. The induced map on lines is therefore bijective, and $f$ is an isomorphism of the two nets.

Since $D$ satisfies condition~(G2), Lemma~\ref{100726a} gives $f\in\AGaL(2,\mF)$. This proves~\eqref{140726f}.

\section{Isomorphisms, automorphisms, and enumeration}\label{120726f}

This section contains a general result on affineness over the prime subfield, a proof of Theorem~\ref{041126d}, and asymptotic formulas for the number of isomorphism classes.

Throughout this section, $\mF=\mF_q$, where $q=p^d$ and $p$ is prime. We regard $\mF^2$ as a $2d$-dimensional vector space over $\mF_p$.

In the introduction, the CI-property of $(\mF^2,+)$ was used to solve Problem A in polynomial time when $d=1$ or $2$. The following theorem allows us to use the same approach for every fixed $d$: in the nontrivial range, every isomorphism between direction graphs is affine over the prime subfield. Thus we do not need to assume that $(\mF^2,+)$ is a CI-group.

\thrml{041126a}
Let  $X=X(\mF,D)$ and $X'=X(\mF,D')$, where $D,D'\subseteq\PG(1,\mF)$. Assume that
$3\le |D|\le q-2$. Then
$$
\iso(X,X')\subseteq\AGL(2d,p).
$$
In particular, the translation group $T$ is normal in $\aut(X)$.
\ethrm
\prf
Let $f\in\iso(X,X')$. Comparing degrees gives $|D|=|D'|$. Passing to the complements of both graphs if necessary, we may assume that $2|D|\le q+1$. Composing with a translation, we may also assume that $f(0)=0$. By Lemma~\ref{090726a}, every $q$-clique in either graph is an affine $\mF_p$-subspace.

Let $L$ be a line through $0$ with direction in $D'$, and put $U=f^{-1}(L)$. Then $U$ is a $q$-clique containing $0$, and hence is an $\mF_p$-linear subspace. We show that
\qtnl{041126b}
f(x+U)=f(x)+L\qquad(x\in\mF^2).
\eqtn

Fix $u\in U\setminus\{0\}$, and let $\tau_u$ be translation by $u$. The automorphism $g=f\tau_u f^{-1}$ has no fixed point and preserves $L$, since $U+u=U$. Since $0,u\in U$ and $U$ is a clique, the direction of $u$ belongs to $D$. Hence $x$ and $x+u$ are adjacent
for every $x\in\mF^2$.

Let $M$ be the line joining $f(x)$ and $f(x+u)$. Its direction belongs to $D'$, so $f^{-1}(M)$ is a
$q$-clique, and hence an affine $\mF_p$-subspace containing $x$ and $x+u$. Thus $u$ belongs to its direction subspace, so translation by $u$ preserves $f^{-1}(M)$. Consequently, $g(M)=M$. If $M$ and $L$ had different directions, their unique intersection point would be fixed by $g$, a contradiction. Therefore
$$
f(x+u)-f(x)\in L.
$$
This also holds for $u=0$. It follows that $f(x+U)\subseteq f(x)+L$, and equality follows by comparing sizes. This proves~\eqref{041126b}.

Choose three distinct lines $L_1,L_2,L_3$ through $0$ with directions in $D'$, and put $U_i=f^{-1}(L_i)$ for $i=1,2,3$. The $L_i$ and $U_i$ are $d$-dimensional $\mF_p$-subspaces, and distinct members of either triple intersect only at $0$. Thus any two members of either triple are complementary in $\mF^2$. By~\eqref{041126b}, $f$ maps the cosets of $U_i$ onto the cosets of $L_i$. The claim in Section~\ref{120726t} now shows that $f\in\AGL(2d,p)$, proving the required inclusion. 

Finally, $T\le\aut(X(\mF,D))\le\AGL(2d,p)$. Since $T$ is normal in $\AGL(2d,p)$, it is also normal in $\aut(X(\mF,D))$.
\eprf

For every fixed $d$, Theorem~\ref{041126a} gives a polynomial-time solution to Problem A. Indeed, if $3\le |D|\le q-2$, the two graphs are isomorphic if and only if some element of $\GL(2d,p)$ maps $S_D$ onto $S_{D'}$. Since
$$
|\GL(2d,p)|<p^{4d^2}=(q^2)^{2d},
$$
this can be tested in time polynomial in $q^2$. If $|D|\in\{0,1,2,q-1,q,q+1\}$, then
$X(\mF,D)$ and $X(\mF,D')$ are isomorphic if and only if
$|D|=|D'|$, by the descriptions given in the introduction.

Theorem~\ref{041126a} also shows that every direction graph with $3\le |D|\le q-2$ is a normal Cayley graph over the additive group $(\mF^2,+)$. The bounds on $|D|$ in Theorem~\ref{041126a} cannot be omitted in general. For $|D|=2$, the graph is isomorphic to $H(2,q)$, whose automorphisms include arbitrary permutations of either coordinate. When $q=5$, a transposition of the first coordinate, with the second coordinate unchanged, is not affine
over $\mF_5$. Taking complements gives the same conclusion for $|D|=q-1$.

The bound in Theorem~\ref{041126a} can be sharpened for almost all direction graphs. Dobson, Spiga, and Verret~\cite[Theorem~1.5]{DobsonSV2016} proved that almost all Cayley graphs over finite abelian groups $A$ have automorphism group $A\rtimes\langle\iota\rangle$, where $\iota:a\mapsto a^{-1}$. For direction graphs, translations and nonzero scalar multiplications give the subgroup $T\rtimes Z$. Theorem~\ref{041126d} shows that almost all direction graphs have no further automorphisms.\medskip

{\em Proof of Theorem~{\rm \ref{041126d}}.}
By Theorems~\ref{080726a} and~\ref{110726cu}, almost all direction graphs satisfy $\aut(X)\le\AGaL(2,\mF)$. The action of $\AGaL(2,\mF)$ on directions has kernel $T\rtimes Z$. Since this subgroup preserves every direction graph, it remains to show that almost all direction sets have trivial stabilizer in $\PGaL(2,\mF)$.

Every nonidentity element $g\in\PGaL(2,\mF)$ fixes at most $\sqrt q+1$ directions. Indeed, if $g$ fixes at least three directions, a projective change of coordinates makes them $\infty,0,1$. Then $g$ acts on $\mF$ as a nonidentity field automorphism. Its fixed points in $\mF$ form a proper subfield, of order at most $\sqrt q$. Including $\infty$ gives the required bound.

A set preserved by $g$ is a union of its cycles. For each nontrivial cycle of length $\ell$, the probability that it is wholly contained in $D$ or in its complement is $2^{1-\ell}\le2^{-\ell/2}$. These events are independent for distinct cycles. Since $g$ moves at least $q-\sqrt q$ directions, we obtain
$$
\Pr(D^g=D)\le2^{-(q-\sqrt q)/2}.
$$
Thus a fixed nonidentity element preserves $D$ with exponentially small probability.

There are $dq(q^2-1)$ elements in $\PGaL(2,\mF)$, so the union bound gives
\qtnl{041126p}
\Pr\bigl(D^g=D\text{ for some }g\ne1\bigr)
\le dq(q^2-1)\,2^{-(q-\sqrt q)/2}.
\eqtn
Since $d\le\log_2q$, the right-hand side tends to $0$. Hence almost all direction sets have trivial stabilizer, and the required equality follows.
\qed \medskip

Theorem~\ref{041126d} determines all isomorphisms from almost every direction graph and allows us to count direction graphs up to isomorphism. Besides the total number of classes, we count those with $\lfloor(q+1)/2\rfloor$ directions; for odd $q$, these graphs have Paley parameters.

\crllrl{051126e}
For almost every direction graph $X=X(\mF,D)$ and every direction graph $X'$ over $\mF$, the set $\iso(X,X')$, if nonempty, is a coset of $T\rtimes Z$ in $\AGaL(2,\mF)$.

Let $I_q$ be the number of isomorphism classes of direction graphs over $\mF$, and let $I_{q,m}$ count those with $m$ directions. For $m=\lfloor(q+1)/2\rfloor$, as $q\to\infty$, we have
$$
I_q\sim\frac{2^{q+1}}{dq(q^2-1)},\qquad
I_{q,m}\sim\frac{\binom{q+1}{m}}{dq(q^2-1)}.
$$
\ecrllr
\prf
Let $X=X(\mF,D)$ satisfy $\aut(X)=G=T\rtimes Z$, as holds for almost all $D$ by Theorem~\ref{041126d}. If $f\in\iso(X,X')$, then
$$
G\le\aut(X')=fGf^{-1}.
$$
Comparing orders gives $fGf^{-1}=G$. Since the normalizer of $G$ in $\sym(\mF^2)$ is $\AGaL(2,\mF)$, we obtain $f\in\AGaL(2,\mF)$. Moreover, $\iso(X,X')=fG$, proving the first assertion.

For the enumeration, put $h=|\PGaL(2,\mF)|=dq(q^2-1)$. If $\aut(X)=G$, then $D$ has trivial stabilizer in $\PGaL(2,\mF)$. Indeed, every element of this stabilizer lifts to an automorphism of $X$, which belongs to $G$ and therefore induces the identity on directions. Thus the orbit of $D$ has size $h$. By the first assertion, this orbit consists of all direction sets $D'$ for which $X(\mF,D')\cong X$.

Let $\varepsilon_q$ be the proportion of direction sets $D$ for which $\aut(X(\mF,D))\ne G$. By estimates~\eqref{280926h}, \eqref{280926g}, and~\eqref{041126p}, we have
$$
\varepsilon_q=o(q^{-B})
\qquad\text{for every fixed }B>0.
$$
In particular, $h\sqrt q\,\varepsilon_q\to0$, since $h=O(q^3\log q)$.

Direction sets with automorphism group $G$ give exactly $(1-\varepsilon_q)2^{q+1}/h$ isomorphism classes. All other direction sets give at most $\varepsilon_q2^{q+1}$ further classes. Hence
$$
I_q=\frac{2^{q+1}}h+O(\varepsilon_q2^{q+1}).
$$
Since $h\varepsilon_q\to0$, this proves the first asymptotic formula.

Among the direction sets of size $m$, at most $\varepsilon_q2^{q+1}$ are exceptional. The same counting argument gives
$$
I_{q,m}=\frac{\binom{q+1}{m}}h
       +O(\varepsilon_q2^{q+1}).
$$
Since $\binom{q+1}{m}\asymp2^{q+1}/\sqrt q$, the relative error is $O(h\sqrt q\,\varepsilon_q)=o(1)$. This proves the second asymptotic formula.
\eprf

Over prime fields, the asymptotic enumeration above can be supplemented by exact counts.

\rmrk
When $\mF=\mF_p$, Theorem~\ref{041126a}, together with the elementary cases discussed in the introduction, shows that $X(\mF,D)$ and $X(\mF,D')$ are isomorphic if and only if $D$ and $D'$ lie in the same $\PGL(2,p)$-orbit. Thus Burnside's lemma gives exact counts
of isomorphism classes.

For $p\ge5$ and $|D|=(p+1)/2$, the graph $X(\mF,D)$ has Paley parameters. It is self-complementary if and only if $D$ and $\ov D$ lie in the same $\PGL(2,p)$-orbit. The isomorphism classes of self-complementary and non-self-complementary graphs in this family were enumerated in{\rm~\cite{KKW16}}.
\ermrk

\section{Concluding remarks}\label{open-problems}
For a field of order $q=p^d$, where $p$ is prime, Theorem~\ref{041126a} yields a polynomial-time solution to Problem A when $d$ is bounded. In general, the same theorem reduces the nontrivial cases to testing whether $S_D$ and $S_{D'}$ are equivalent under $\GL(2d,p)$. However, enumerating this group does not give a polynomial-time algorithm when $d$ is unbounded. It remains open whether Problem A can be solved in time polynomial in $q^2$ with an exponent independent of $d$.

The definition of a direction graph also extends to arbitrary affine planes. Let~$\Pi$ be an affine plane of order $q$, and let $D$ be a set of its parallel classes. Define $X(\Pi,D)$ on the point set of $\Pi$, with two distinct points adjacent if and only if the line joining them belongs to a class in $D$. For $2\le |D|\le q$, this graph is strongly regular with Latin square parameters.

\medskip
\noindent{\bf Problem B.}
For which affine planes $\Pi$ and sets $D$ can the parallel classes in $D$ be canonically recovered from $X(\Pi,D)$? Under what additional assumptions does one have
$$
\aut(X(\Pi,D))=\aut(\Pi)_D,
$$
where $\aut(\Pi)_D$ is the setwise stabilizer of $D$ in the collineation group of $\Pi$?
\medskip

One can also consider graphs defined by spreads in higher-dimensional vector spaces. Let $\cS$ be a spread of a finite vector space $V$: its members are subspaces of equal dimension, and every nonzero vector of $V$ belongs to exactly one member of~$\cS$. For $D\subseteq\cS$, define $X(V,D)$ by joining distinct vertices $x,y\in V$ if and only if $x-y$ belongs to a member of $D$. These graphs need not be strongly regular. Can isomorphism between two such graphs be tested in time polynomial in the number of vertices, given explicit representations of the vector spaces and the selected spread components?

\section*{Acknowledgments}

This project was partially supported by the Center for Advanced Studies in Mathematics, Ben-Gurion University of the Negev, Beer Sheva, Israel.  The second author is supported by the Natural Science Foundation of Hebei Province (A2023205045) and the 111 Center (Grant No.D26018). The third author thanks Sergey Goryainov for helpful discussions.


\begin{thebibliography}{1}

\bibitem{AlspachN1999}
B.~Alspach and L.~A. Nowitz, \emph{Elementary proofs that {$\mZ^2_p$} and {$\mZ^3_p$} are {CI}-groups}, European J. Combin. \textbf{20} (1999), no.~7, 607--617.

\bibitem{Babai1977}
L.~Babai, \emph{Isomorphism problem for a class of point-symmetric structures}, Acta Math. Acad. Sci. Hungar. \textbf{29} (1977), no. 3-4, 329--336. 

\bibitem{Babai2016GI}
L.~Babai, \emph{Graph isomorphism in quasipolynomial time}, in
Proceedings of the 48th ACM Symposium on Theory of Computing (STOC 2016),
ACM, 2016, 684--697.

\bibitem{Ball2003}
S.~Ball, \emph{The number of directions determined by a function over a finite
  field}, J. Combin. Theory Ser. A \textbf{104} (2003), no.~2, 341--350.

\bibitem{BlokhuisBBSS1999}
A.~Blokhuis, S.~Ball, A.~E. Brouwer, L.~Storme, and T.~Sz\H{o}nyi, \emph{On the
  number of slopes of the graph of a function defined on a finite field}, J.
  Combin. Theory Ser. A \textbf{86} (1999), no.~1, 187--196.

\bibitem{BrouwerM2022}
A.~E. Brouwer and H.~Van~Maldeghem, \emph{Strongly regular graphs}, Encyclopedia of Mathematics and its Applications, vol. 182, Cambridge University Press, Cambridge, 2022.

\bibitem{BrouwerGSY2026}
A.~E. Brouwer, S.~Goryainov, L.~Shalaginov, and C.~H.~Yip, \emph{Cliques in Paley graphs of square order and in Peisert graphs}, Des. Codes Cryptogr., \textbf{94} (2026), no.~5, Paper No.~101. 

\bibitem{CaiGGP2025}
J.~Cai, J.~Guo, A.~L. Gavrilyuk, and I.~Ponomarenko,
\emph{A large family of strongly regular graphs with small Weisfeiler-Leman dimension}, Combinatorica \textbf{45} (2025), no.~2, Art.~20, 19 pp.

\bibitem{CaraRV2014}
P.~Cara, S.~Rottey, and G.~Van~de Voorde, \emph{The isomorphism problem for linear representations and their graphs}, Adv. Geom. \textbf{14} (2014), no.~2, 353--367.

\bibitem{DobsonSV2016}
E.~Dobson, P.~Spiga, and G.~Verret, \emph{Cayley graphs on abelian groups}, Combinatorica \textbf{36} (2016), no.~4, 371--393.

\bibitem{FonDerFlaass2002}
D.~G. Fon-Der-Flaass, \emph{New prolific constructions of strongly regular graphs}, Adv. Geom. \textbf{2} (2002), no.~3, 301--306.

\bibitem{HanakiHP2022}
A.~Hanaki, T.~Hirai, and I.~Ponomarenko, \emph{On a huge family of non-schurian Schur rings}, Electron. J. Combin. \textbf{29} (2022), no.~2, Paper No.~P2.14, 7 pp.

\bibitem{HirasakaM2001}
M.~Hirasaka and M.~Muzychuk, \emph{An elementary abelian group of rank $4$ is a {CI}-group}, J. Combin. Theory Ser. A \textbf{94} (2001), no.~2, 339--362.

\bibitem{HirokiK2014}
S.~Hiroki Koike-Quintanar and I.~Kov\'acs, \emph{Isomorphic tetravalent cyclic Haar graphs}, Ars Math. Contemp. \textbf{7} (2014), 215--235.

\bibitem{KKW16}
M.~Klin, N.~Kriger and A. Woldar,  \emph{On the existence of self-complementary and non-self-complementary strongly regular graphs with Paley parameters}, J. Geom. \textbf{107} (2016), no.~2, 329--356.

\bibitem{Somlai2011}
G.~Somlai, \emph{Elementary abelian {$p$}-groups of rank {$2p+3$} are not {CI}-groups}, J. Algebraic Combin. \textbf{34} (2011), no.~3, 323--335.

\bibitem{XiongYip2026}
M.~Xiong and C.~H.~Yip, \emph{Extensions of the Carlitz--McConnel and Blokhuis--Sziklai theorems for unions of cyclotomic classes}, Bull. Lond. Math. Soc. \textbf{58} (2026), no. 12, Paper No. e70553. 

\bibitem{Yip2024}
C.~H.~Yip, \emph{Erd\H{o}s--Ko--Rado theorem in Peisert-type graphs},
Canad. Math. Bull. \textbf{67} (2024), no.~1, 176--187.

\bibitem{Yip2026}
C.~H.~Yip, \emph{Van Lint--MacWilliams' conjecture and maximum cliques in Cayley graphs over finite fields, II}, J. Combin. Theory Ser. A \textbf{221} (2026), Paper No.~106162.

\end{thebibliography}
\end{document}